\documentclass[preprint2]{aastex631}
\usepackage{amsmath}
\usepackage{makecell}
\begin{document}

\title{Data-constrained MHD Simulation of Eruptive and Confined Flare Eruptions in AR 13663}

\author[0000-0002-6018-3799]{Nian Liu}
\affiliation{Institute for Space Weather Sciences, New Jersey Institute of Technology, Newark, NJ 07102-1982, USA; nian.liu@njit.edu}

\author[0000-0001-5121-5122]{Satoshi Inoue}
\affiliation{Institute for Space Weather Sciences, New Jersey Institute of Technology, Newark, NJ 07102-1982, USA; nian.liu@njit.edu}

\author[0000-0002-8179-3625]{Ju Jing}
\affiliation{Institute for Space Weather Sciences, New Jersey Institute of Technology, Newark, NJ 07102-1982, USA; nian.liu@njit.edu}
\affiliation{Big Bear Solar Observatory, New Jersey Institute of Technology, 40386 North Shore Lane, Big Bear City, CA 92314-9672, USA}

\author[0000-0001-9046-6688]{Keiji Hayashi}
\affiliation{Center for Computational Heliophysics, New Jersey Institute of Technology, University Heights, Newark, NJ 07102-1982, USA}

\author[0000-0002-5233-565X]{Haimin Wang}
\affiliation{Institute for Space Weather Sciences, New Jersey Institute of Technology, Newark, NJ 07102-1982, USA; nian.liu@njit.edu}
\affiliation{Big Bear Solar Observatory, New Jersey Institute of Technology, 40386 North Shore Lane, Big Bear City, CA 92314-9672, USA}

\begin{abstract}

We present data-constrained magnetohydrodynamic (MHD) simulations performed in spherical coordinates to investigate three consecutive flares (two X1.3-class eruptive flares and one M7.5-class confined flare) produced by solar active region 13663 within a 6h interval on 2024 May 5. The simulations are initialized from nonlinear force-free field (NLFFF) extrapolations based on photospheric vector magnetograms and evolved under the zero-$\beta$ MHD approximation. Magnetic reconnection is locally enhanced at locations inferred from the evolution of AIA 1600~\AA\ flare ribbons, leading to the formation of highly twisted magnetic flux ropes (MFRs) and successful eruptions in the two X1.3 events associated with CMEs. For the confined M7.5 flare, AIA EUV observations are further incorporated to evaluate and refine the pre-flare NLFFF configuration and guide the simulation setup. The results indicate that the confinement is governed primarily by the location of the initial reconnection: unlike the eruptive cases, the reconnection does not produce a magnetic configuration favorable for the formation and upward development of an erupting MFR. These results highlight the importance of the early stage reconnection geometry in determining whether a flare develops into an eruptive or confined event. Such a conclusion is based on larger scale coronal modeling in spherical coordinates. 

\end{abstract}


\section{Introduction} \label{sec:intro}
Solar flares and coronal mass ejections (CMEs) are among the most intensive phenomena associated with solar magnetic activity, capable of accelerating energetic particles \citep{Shibata2011} and generating large scale magnetic disturbances \citep{Webb2012} that can significantly influence space weather. Although solar flares and CMEs are both closely related to rapid reconfigurations of coronal magnetic fields \citep{Toriumi2019}, the physical mechanisms governing their co-occurrence remain unclear. A variety of mechanisms have been proposed to account for the initiation and subsequent evolution of solar eruptions including magnetic reconnection and MHD instabilities. For example, reconnection dominated mechanisms include tether-cutting reconnection \citep{Moore2001, Kusano2020}, in which reconnection between strongly sheared field lines forms or enhances a magnetic flux rope (MFR) in the low corona, often during the early phase of a flare, and the breakout model \citep{Antiochos1999}, which focuses on the subsequent evolution of an MFR whose rise and eventual eruption as an CME are facilitated by the removal or weakening of the overlying magnetic confinement. Besides magnetic reconnection, magnetohydrodynamic (MHD) instabilities, including the torus instability (TI; \citealt{Kliem2006}) and kink instability (KI; \citealt{Torok2004}), also play important roles in determining whether a flare develops into a CME. 

Flares with and without temporally associated CMEs are commonly referred to as eruptive and confined flares, respectively. However, recent observational and numerical studies have shown that some confined flares may initially exhibit eruptive behavior, in which an MFR rises but is subsequently halted before developing into a successful CME \citep{Zhong2021, Jiang2023, Liu2021}. These studies, however, have mainly investigated individual failed eruptions, leaving unclear which aspects of the magnetic evolution determine why some flares become eruptive while others remain confined under similar magnetic conditions. While statistical studies such as \citet{Myers2015, Jing2018} have identified critical parameters, such as the decay index and magnetic twist, for distinguishing between stable and unstable regimes, the challenges are still exist in isolating the effects of individual physical processes because the events in originate from different active regions with distinct magnetic configurations. Comparing successive eruptive and confined flares within the same active region therefore provides an opportunity to minimize variations in the large-scale magnetic environment and to determine whether a confined flare is intrinsically non-eruptive or represents a failed eruption.

In this study, we focus on three consecutive flares of comparable intensity that occurred in NOAA Active Region (AR) 13663 within a 6h period on 2024 May 5, with onset times at 05:57, 09:53, and 11:41 UT. The first and third events were X1.3 flares associated with CMEs, whereas the second event was a confined M7.5 flare. For each flare, data-constrained MHD simulations are performed using reconstructed 3D coronal magnetic fields under the force-free assumption, i.e., nonlinear force-free fields (NLFFFs; \citealt{Wiegelmann2004, Inoue2016}), as the initial conditions. To destabilize the initial force-free equilibrium, artificial perturbations of anomalous terms may be introduced during the early phase of the simulation and then removed once the system becomes dynamically unstable \citep{Jiang2018, Amari2018, Guo2021, Liu_2026}. 

Since the magnetic environments of the three flares are expected to be highly similar, particularly in their large-scale structures, (extreme-) ultraviolet (EUV/UV) observations from the Atmospheric Imaging Assembly (AIA; \citealt{Lemen2012}) onboard the Solar Dynamics Observatory (SDO; \citealt{Pesnell2012}) are carefully examined and compared with the simulation results before and after the flares to assess whether the simulations provide appropriate representations of the observed events. The detailed uses of the observations are described in \S2, which presents the observations and methodology, and in \S3, which presents the results. Finally, we summarize the physical implications of this study, and outline directions for future work in \S4.

\section{Observations and Numerical Methods}

\subsection{Observation}

\begin{figure*}[ht]
\includegraphics[width=\textwidth]{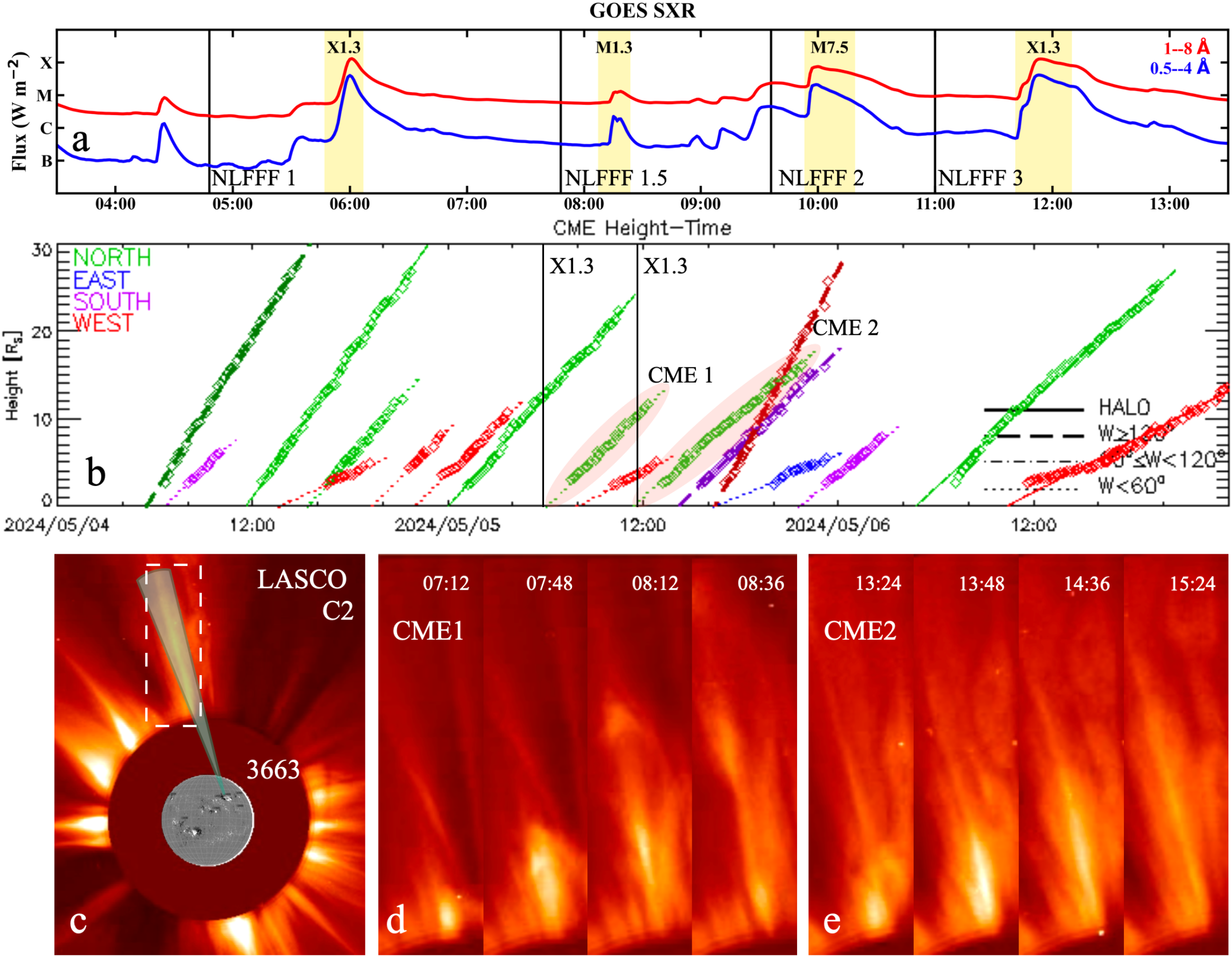}
\caption{
(a) GOES-16 soft X-ray flux profiles in the 0.5–4~\AA\ and 1–8~\AA\ passbands. The yellow-shaded intervals indicate the durations of the corresponding flares. Four black vertical lines mark the times of the HMI vector magnetograms used to construct the NLFFF initial conditions for Run 1, Run 1.5, Run 2, and Run 3, respectively.
(b) Time–height profiles of the CMEs derived from SOHO/LASCO observations. The two vertical lines mark the onset times of the two X1.3 flares, and the shaded regions identify CME1 and CME2 associated with these events.
(c) SOHO/LASCO C2 image showing the propagation directions of CME1 and CME2 identified in panel (b). The white dashed boxes indicate the fields of view shown in panels (d) and (e).
(d,e) Height evolution of CME1 and CME2, respectively.
}
\label{observation}
\end{figure*}

Despite the occurrence of numerous flares covering a wide range of intensities (from C to X class) and including both eruptive and confined events, NOAA AR 13663 exhibited a notable consistency in the association between significant flares (\>M5.0) and CMEs during 2024 May 4–6. At least one significant flare on each day was observed to be associated with a northward tilted CME exhibiting similar propagation directions and speeds. Specifically, Figure~\ref{observation} shows that both X1.3 flares on May 5 were temporally associated with northward propagating CMEs, as indicated by the fan-shaped region in Figure~\ref{observation}(c). These two CMEs, denoted CME1 and CME2 in Figure~\ref{observation}(d-e), exhibit highly similar morphologies and propagation speeds, as illustrated by the shaded regions in Figure~\ref{observation}(b). CME2 has been investigated by \citealt{Liu_2026}, who found that its evolution is consistent with that reproduced by the MHD simulation of the X1.3 flare at 11:41 UT. Furthermore, \citealt{Zhang2026} identified the X4.5 flare from the same active region as a strong candidate source of another northward-propagating CME based on MHD simulations. In addition, the M9.1 flare that occurred on May 4 was also temporally associated with a northward CME exhibiting a traceback location and propagation direction similar to those of the other three events, namely the two X1.3 flares on May 5 and the X4.5 flare on May 6. Taken together, these observations make the M7.5 flare at 09:53 UT particularly unique, as it was the only significant flare in this active region between May 4 and 6 that was not associated with a CME. For clarity in the following discussion, we focus on the three flares that occurred on May 5 at 05:57, 09:53, and 11:41 UT and designate them as MFL1 (major-flare), MFL2, and MFL3, respectively.

\begin{figure*}[ht]
\centering
\includegraphics[width=\textwidth]{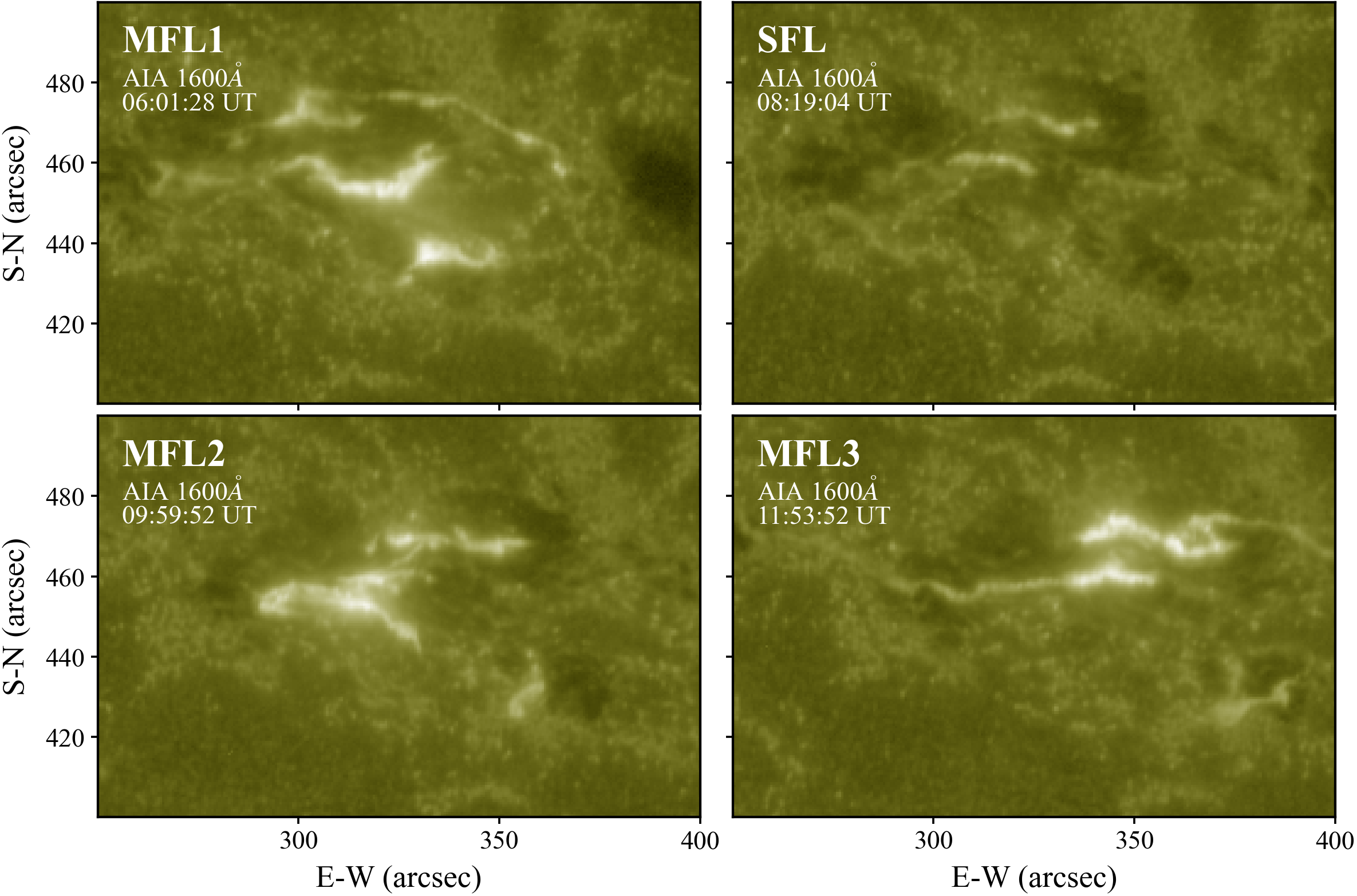}
\caption{AIA 1600\AA\ UV emission images at the peak time of each corresponding event.
}
\label{1600}
\end{figure*}

\subsection{Numerical Methods}

In this report, the NLFFF extrapolations and subsequent data-constrained MHD simulations are performed using the relaxation method of \citet{Inoue2014, Inoue2016}, which solves the zero-$\beta$ MHD equations under the assumption that magnetic pressure dominates over gas pressure in the corona \citep{Gary2001}. The normalized governing equations are

\begin{equation}
    \frac{\partial\rho}{\partial t} + \nabla \cdot(\rho\textbf{\textit{v}}) = \nu_{\rho} \nabla^{2} (\rho-\rho_0)
\end{equation}
\begin{equation}
    \frac{\partial \textbf{\textit{v}}}{\partial t} = -(\textbf{\textit{v}} \cdot \nabla)\textbf{\textit{v}} + \frac{1}{\rho}\textbf{\textit{J}}\times \textbf{\textit{B}} + \nu \nabla^2 \textbf{\textit{v}},
\end{equation}
\begin{equation}
    \frac{\partial \textbf{\textit{B}}}{\partial t} = \nabla \times (\textbf{\textit{v}} \times \textbf{\textit{B}}) + \eta \nabla^2 \textbf{\textit{B}} - \nabla\eta\times \textbf{\textit{J}} -\nabla \phi,
\end{equation}
\begin{equation}
    \textbf{\textit{J}} = \nabla \times \textbf{\textit{B}},
\end{equation}
\begin{equation}
    \frac{\partial \phi}{\partial t} + c_h^2\nabla \cdot \textbf{\textit{B}} = -\frac{c_h^2}{c_p^2}\phi,
\end{equation}

Here, $\textbf{\textit{v}}$, $\textbf{\textit{B}}$, $\textbf{\textit{J}}$ represent the plasma velocity, magnetic flux density, and electric current density, respectively. A additional density diffusion term, $\nu_{\rho} \nabla^{2} (\rho-\rho_0)$ was included in the continuity equation to smooth density fluctuations relative to the initial density distribution ($\rho_0 = |B_{NLFFF}|$) and improve numerical stability. The parameters  $\nu$ and $\eta$ denote viscosity and resistivity, respectively. To reduce numerical divergence (${\bf \nabla}\cdot{\bf B}$), a potential $\phi$ is applied, with constant values of 0.1 for $c_p^2$ and 0.04 for $c_h^2$ (\citealt{Dedner2002}). All calculations are carried out in dimensionless form, with the normalization parameters summarized in Table~1.

\begin{deluxetable}{lcc}[h]
\tablecaption{Normalization of Variables} 
\tabletypesize{\scriptsize} 
\tablehead{
\colhead{Variable} & \colhead{Normalized by} & \colhead{Value}
} 
\startdata 
\textit{Length}         &  $L^*$       &   364.4 Mm                    \\ 
\textit{Magnetic field} &  $B^*$       &   4000 G                      \\
\textit{Density}        &  $\rho^*$    &   $|B^*|$                     \\ 
\textit{Velocity}       &  ${V_A}^*$   &   $B^*/(\mu_0\rho^*)^{1/2}$   \\ 
\textit{Time}           &  $t_A^*$  &   $L^*/{V_A}^*$               \\ 
\textit{Current density}&  $J^*$         &   $B^*/(u_0L^*)$                \\ 
\enddata
\tablecomments{$\mu_0$ represents the vacuum magnetic permeability.}
\end{deluxetable}

Most importantly, a major modification to the relaxation model compared with previous studies \citep{Inoue2016, Liu2023, Liu_2026} is the adoption of spherical coordinates instead of Cartesian coordinates. The spherical geometry more naturally represents the curvature of the solar surface and allows the computational domain to better accommodate the large-scale expansion and propagation of MFRs, thereby reducing artificial interactions with the lateral boundaries.

\subsubsection{NLFFF 1-3}

For MFL1–MFL3, NLFFF extrapolations are performed to provide the initial magnetic fields for the MHD simulations, using the $hmi.sharp\_cea$ series magnetograms \citep{Bobra2014} obtained from the Helioseismic and Magnetic Imager (HMI; \citealt{Scherrer2012}) onboard SDO as the bottom boundary condition. For the two X1.3 flares, the magnetograms are taken approximately 1 hr before flare start time. For the second flare, however, the NLFFF is constructed from a magnetogram only about 20 minutes before the flare onset because of the rapidly evolving magnetic environment, as suggested by the soft X-ray emission profile shown in Figure~\ref{observation}(a). In the initial extrapolation attempts, each NLFFF calculation starts from a potential field \citep{Sakurai1982} derived from the radial component of the photospheric magnetic field. The transverse magnetic field at the bottom boundary is gradually changed from the potential-field configuration toward the observed vector field using an iterative procedure:
\begin{equation}
    \textbf{\textit{B}}_{sim} = \xi\textbf{\textit{B}}_{observation}+(1-\xi)\textbf{\textit{B}}_{potential} ,
\end{equation}
where $\xi$ is gradually increased from 0, corresponding to the potential-field boundary, to 1, corresponding to the fully observed vector magnetic field, according to the force-free optimization criterion described by \citet{Inoue2011}. The NLFFFs constructed before each flare are labeled as NLFFF 1, NLFFF 2, and NLFFF 3. 

Two commonly used parameters related to MHD instabilities, the twist number ($T_w$, \citealt{Torok2004}) and decay index ($n$, \citealt{Kliem2006}), are calculated to assist in identifying and tracking the MFR. The twist number quantifies the number of turns that a magnetic field line winds around the flux rope axis, whereas the decay index characterizes how rapidly the overlying confining magnetic field decreases with height is typically evaluated using the corresponding potential field $B_{t,pot}$. Their definitions are given by:

\begin{equation}
    T_w = \int_L \frac{\mu_0 J_{||}}{4\pi|B|}dl
\end{equation}

and

\begin{equation}
    n = -\frac{\partial log(B_{t,pot})}{\partial log(h)}
\end{equation}
where $J_{||}$ is the parallel component of the current density along the magnetic field direction, $l$ is the length along a given magnetic field line, and $h$ represents the height above the solar surface. Since spherical coordinates are adopted, the height $h$ is replaced by the radial coordinate $r$, allowing the decay index to be evaluated more consistently with the intrinsic curvature of the solar surface.

The NLFFF extrapolation is performed within a spherical wedge domain spanning 28.8$^\circ$ × 24$^\circ$ × 0.8 $R_{\odot}$, using a uniform grid of 480 × 400 × 400 points. Because the physical area of a grid cell varies with latitude in spherical coordinates, the magnetic flux density is adjusted according to the latitude of each grid point, with the values at 0$^\circ$ latitude used as the reference and left unchanged.

\subsubsection{MHD Modeling}

Starting from the corresponding NLFFF, the MHD simulations can be performed with different treatments of the boundary conditions depending on the purpose of the investigation. A commonly adopted approach is to apply a relaxation procedure, in which the transverse magnetic field at the bottom boundary is allowed to evolve with time while the normal component is kept fixed. As reported by \citet{Liu_2026}, this treatment gradually relaxes the coronal magnetic field toward a lower-energy, less-sheared, and more potential-like state because the extrapolated magnetic field does not sufficiently satisfy the force-free condition. However, except for some extremely energetic flare cases \citep{Jiang2018, Inoue2018b, Inoue2021}, this procedure is generally inefficient at initiating magnetic reconnection when only uniform explicit resistivity or numerical resistivity is employed. Therefore, to enhance magnetic reconnection and drive the system into a more dynamically active state, we apply anomalous resistivity in high-current regions \citep{Yokoyama&Shibata1994} while keeping the bottom boundary fixed to prevent overly rapid relaxation of the photospheric magnetic field. This treatment is used to destabilize the MHD initial condition, with the resistivity prescribed as
\begin{equation}
    \eta = 
\begin{cases} 
    \eta_0 & \text{for } J \leq J_c \\
    \eta_0 + \eta_2 \left(\frac{J-J_c}{J_c} \right)^2 & \text{for } J > J_c
\end{cases}
\end{equation}
where $J_c$ is the critical current-density threshold and is set to $J=40$ in normalized units, $\eta_0 = 1.0\times10^{-5}$ is the background resistivity, and $\eta_2$ controls the enhancement of resistivity in regions where $J>J_c$.

\subsection{Observation-Informed Modeling}

Although the three flares occurred within a relatively short interval in the same active region, their different eruptive behaviors suggest that the details of the pre-flare magnetic configuration and reconnection processes may play important roles in determining their subsequent evolution. Therefore, additional observational constraints are needed to better represent the specific magnetic conditions and reconnection processes associated with each event. In this study, observational constraints are incorporated into the simulation setup in two main ways. First, the temporal evolution of flare ribbons observed in AIA 1600 \AA\ is used to identify the preferred locations for applying anomalous resistivity and to guide the selection of its enhancement coefficient ($\eta_2$). Second, the morphology and evolution of coronal loops observed in AIA 171 \AA\ are used to evaluate and refine the NLFFF configuration adopted as the initial condition for the simulation of the second flare.

\subsubsection{Flare Ribbon Guided Reconnection Enhancement}

\begin{figure*}[ht]
\centering
\includegraphics[width=\textwidth]{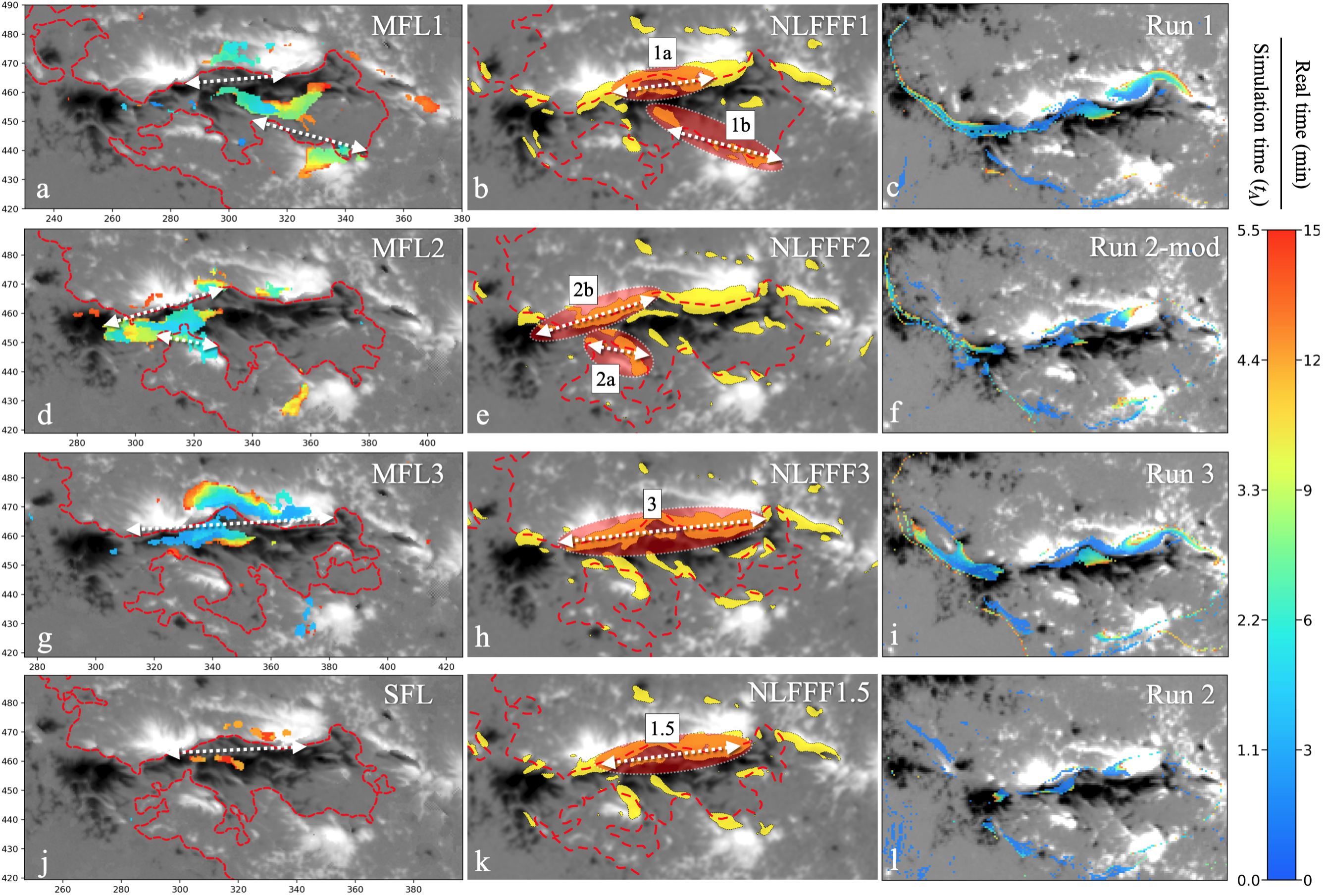}
\caption{
(a, d, g, j) Temporal evolution of the brightening flare ribbons for MFL1–3 and SFL, respectively, superimposed on the corresponding magnetograms. The color progression from cool to warm indicates the temporal sequence of the appearing ribbon fronts. The double-headed dashed arrows mark the estimated locations of magnetic reconnection for each event.
(b, e, h, k) Current density distributions with $|J|>40$, derived from NLFFF1–3 and NLFFF1.5, respectively, superimposed on the corresponding magnetograms. The double-headed dashed arrows indicate the estimated reconnection regions identified in panels (a, d, g, j), while the labeled shaded regions mark the locations where anomalous resistivity is applied in Runs 1–3 and Run 1.5, respectively.
(c, f, i, l) Temporal evolution of the regions exhibiting an increase in magnetic twist greater than 0.5 in Run 1, Run 2-mod, Run 3, and Run 2, respectively, superimposed on the corresponding magnetograms. The progression from cool to warm colors indicates the temporal sequence of the newly reconnected footpoint regions. 
}
\label{ribbon}
\end{figure*}

According to the standard CSHKP two-ribbon flare model \citep{Carmichael1964, Sturrock1966, Hirayama1974, Kopp1976}, flare ribbons trace the footpoints of magnetic field lines undergoing reconnection in the corona, providing an observational proxy for identifying the locations of magnetic reconnection. Figure~\ref{1600} presents the AIA 1600~\AA\ emission at the peak time of each flare, showing that the flare ribbons exhibit distinct morphologies and brightening intensities among the three events. To further characterize their spatial differences and temporal evolution, the flare ribbons observed in AIA 1600~\AA\ are superimposed on the corresponding HMI magnetograms. As shown in Figure~\ref{ribbon}, the ribbon evolution is color-coded from cool to warm colors with increasing time, and the inferred reconnection regions are indicated by the double-headed dashed arrows. 

\begin{figure*}[ht]
\centering
\includegraphics[width=\textwidth]{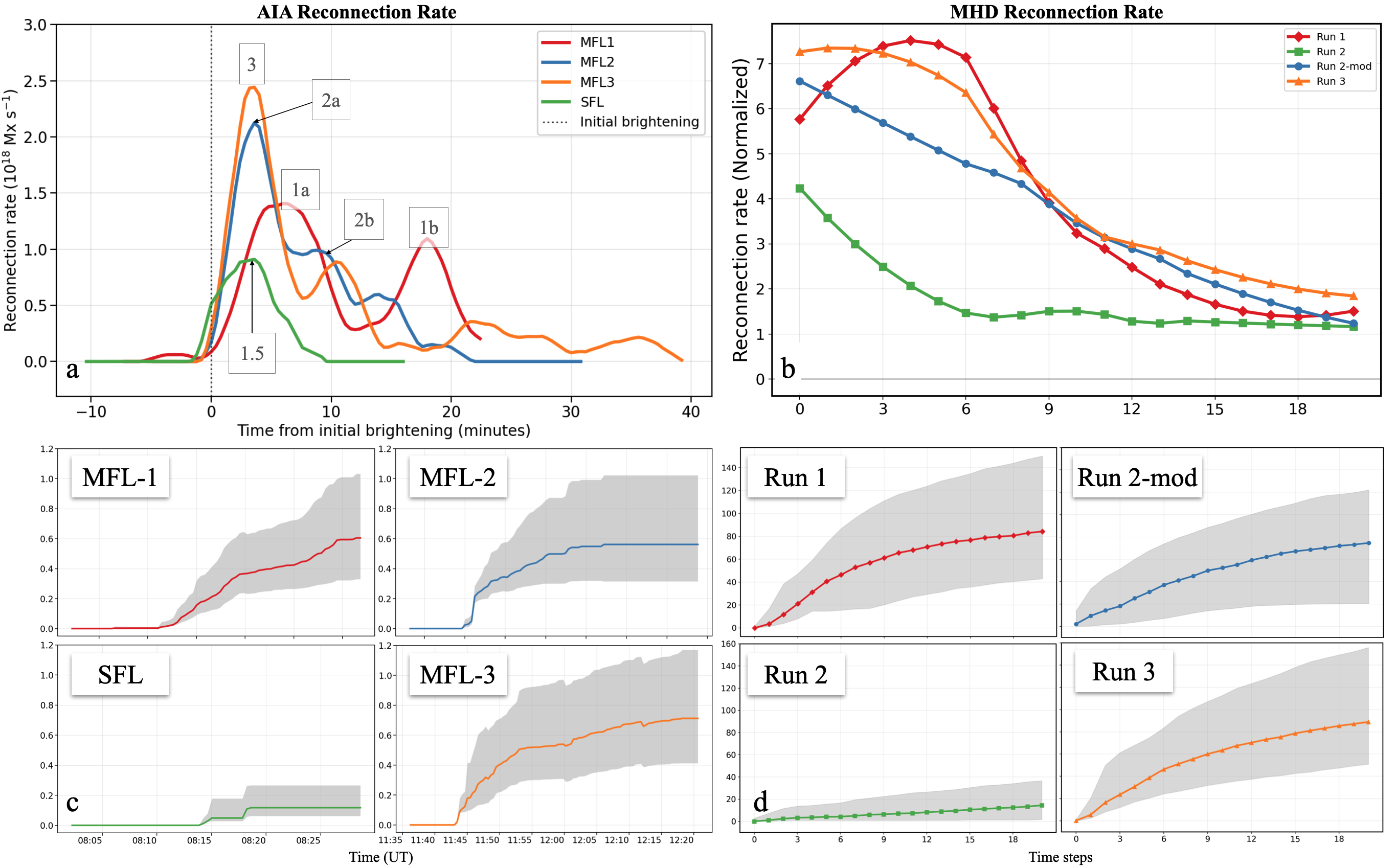}
\caption{
(a) Reconnection rate profiles inferred from AIA 1600~\AA\ UV observations for the four flares analyzed in this study. The vertical dotted lines mark the onset of the initial ribbon brightenings.
(b) Reconnection rate profiles calculated from the outputs of Runs 1–3 and Run 2-mod.
(c) Temporal evolution of the total unsigned reconnected magnetic flux inferred from the AIA 1600~\AA\ observations for each event.
(d) Temporal evolution of the total unsigned reconnected magnetic flux calculated from the outputs of Runs 1–3 and Run 2-mod.
}
\label{rates}
\end{figure*}

Using NLFFF1–NLFFF3 as the corresponding initial conditions, the observation-informed simulations (denoted as Runs 1, 2, and 3) restrict the application of anomalous resistivity to the locations inferred from the flare-ribbon evolution of each event, as indicated by the shaded regions in Figure~\ref{ribbon}(b, e, h). For MFL1, the observed reconnection-rate profile (red curve in Figure~\ref{rates}a) exhibits two distinct peaks, corresponding to two reconnection regions, 1a and 1b, shown in Figure~\ref{ribbon}(b). Accordingly, anomalous resistivity is first applied in region 1a during the initial phase of Run 1, followed by region 1b during the relaxation phase, when the transverse magnetic field at the bottom boundary is allowed to evolve freely. For MFL2, two reconnection regions, 2a and 2b, are also identified, but the observed reconnection rate profile does not exhibit two clearly separated peaks. Therefore, anomalous resistivity is applied simultaneously to both regions in Run 2. In contrast, MFL3 exhibits only one pair of flare ribbons, and anomalous resistivity is applied exclusively in region 3 of Run 3.

In addition to identifying the reconnection locations, the flare ribbon observations are used to estimate the magnitude of magnetic reconnection during each event. 
By combining the temporal evolution of the flare ribbons with the corresponding photospheric magnetograms, the cumulative reconnected magnetic flux (Figure~\ref{rates}c) and the observationally inferred reconnection rate (Figure~\ref{rates}a) are estimated following the method described by \citet{Qiu2004, Kazachenko2017}:

\begin{equation}
    R_{\rm obs} = \frac{d\Phi_{rib} }{dt}
            = \frac{d}{dt}\int|B_r|dS_{t,\rm obs},
\end{equation}

where $\Phi_{rib}$ and $R_{\rm obs}$ represent the total unsigned reconnected magnetic flux and reconnection rate derived from the AIA observations, respectively. $B_r$ is the radial component of the magnetic field, and $S_{t,\rm obs}$ denotes the time dependent cumulative ribbon area. Here, $S_{t,\rm obs}$ includes all pixels that have exhibited ribbon brightening up to time t, including those that brightened at earlier times and subsequently dimmed. Based on the relative magnitudes of the observed reconnection rates shown in Figure~\ref{rates}(a), the enhancement coefficient $\eta_2$ in Equation~(10) is set to $2.5\times10^{-4}$ for Run 1, half the value adopted for Runs 2 and 3 ($5.0\times10^{-4}$).

\subsubsection{Observation Guided Refinement of NLFFF2}

\begin{figure*}[ht]
\centering
\includegraphics[width=\textwidth]{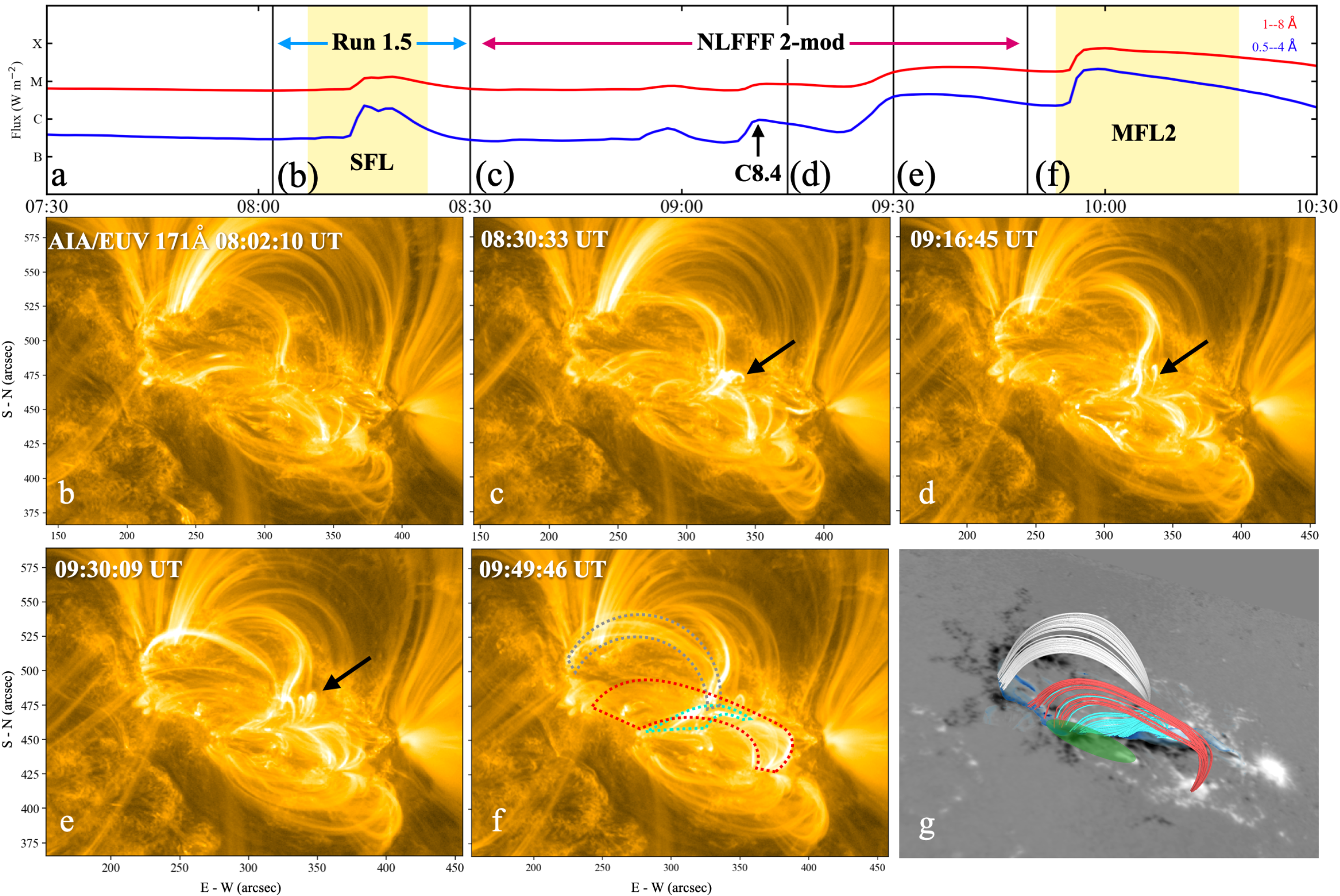}
\caption{
(a) GOES-16 soft X-ray flux profiles in the 0.5–4~\AA\ and 1–8~\AA\ passbands. The yellow-shaded intervals indicate the durations of SFL and MFL2, while the five black vertical lines mark the times of the AIA images shown in panels (b–f).
(b–f) AIA 171~\AA\ EUV images illustrating the small-scale brightening and loop evolution between SFL and MFL2. The dotted contours outline the pre-flare coronal loop structures of interest.
(g) NLFFF2-mod magnetic field-line groups, color coded to match the corresponding loop structures outlined in panels (f). The green shaded region marks the location where anomalous resistivity is applied in Run 2 and Run 2-mod.
}
\label{2mod}
\end{figure*}

The NLFFF 2 configuration used as the initial condition for Run 2 is further refined for several reasons. First, unlike NLFFF 1 and NLFFF 3, which are constructed from magnetograms acquired during relatively stable periods of the GOES soft X-ray (SXR) emission, NLFFF 2 is constructed from a magnetogram obtained during a period of enhanced SXR activity, shortly before the onset of MFL2 (see Figure~\ref{observation}a). Second, an M1.3 flare, hereafter denoted as SFL (small flare), occurred 1.5h before MFL2. Following SFL, the SXR emission become variable, accompanied by persistent reconnection related loop evolution observed near the core PIL, as indicated by the black arrows in Figure~\ref{2mod}(d–e), including at least one episode associated with a C8.4 flare marked in Figure~\ref{2mod}(a). These brightenings appear to be associated with constant magnetic restructuring in the core region where reconnection is expected to occur in the following MFL2. Third, the spatial distribution of the SFL flare ribbons closely resembles that of MFL3, although the inferred reconnection rate is considerably lower. This similarity suggests that SFL may have altered the coronal magnetic connectivity in a manner relevant to the subsequent evolution of MFL2, which may not be adequately captured by NLFFF 2 extrapolated directly from the photospheric magnetogram. Therefore, a modified magnetic configuration, denoted as NLFFF 2-mod, is constructed to better account for the observed magnetic evolution preceding MFL2, particularly the effects of SFL and the subsequent reconnection activity.

In order to preserve the resulting magnetic structure from SFL, a simulation of this event, denoted as Run 1.5, is performed using an NLFFF extrapolated from a magnetogram obtained before SFL as the initial condition (NLFFF 1.5 in Figure~\ref{observation}). Following the same observation-informed MHD modeling procedure as Runs 1–3, anomalous resistivity is imposed in region 1.5 in Figure~\ref{ribbon}(k), as inferred from the corresponding ribbon evolution shown in Figure~\ref{ribbon}(j). The enhancement coefficient is set to $\eta_2 = 1.0\times10^{-4}$ based on the reconnection rate estimate represented by the green curve in Figure~\ref{rates}(a). As described in \S2.2.2, the resulting 3D magnetic field is relaxed toward a potential-like state, which can then be used as the initial condition for a new NLFFF extrapolation to better preserve the post-flare loop structures produced by SFL. The resulting configuration (NLFFF 2-mod) is shown in Figure~\ref{2mod}(g) and exhibits a connectivity structure similar to that observed in the AIA 171~\AA\ image in Figure~\ref{2mod}(f). Finally, using NLFFF 2-mod as the initial condition, a modified simulation of MFL2, referred to as Run 2-mod, is performed following the same procedure as Run 2.

To evaluate the consistency between the MHD simulation results and observations, the reconnection rate in the simulations is estimated using an approach similar to that applied to the observations:

\begin{equation}
    R_{\rm sim} = \frac{d\Phi_{t_w} }{dt}
            = \frac{d}{dt}\int|B_r|dS_{t,\rm sim},
\end{equation}

where, in contrast to Equation~(10), $S_{t,\rm sim}$ is defined as the area in which the magnitude of the twist number increases by more than 0.5. Such an increase is taken as an indicator of effective reconnection and the associated change in magnetic connectivity. The temporal evolution of $S_{t,\rm sim}$ is shown in Figure~\ref{ribbon}(c, f, i, l) for Run 1, Run 2-mod, Run 3, and Run 2, respectively. 

\section{Results}

\begin{figure*}[ht]
\centering
\includegraphics[width=\textwidth]{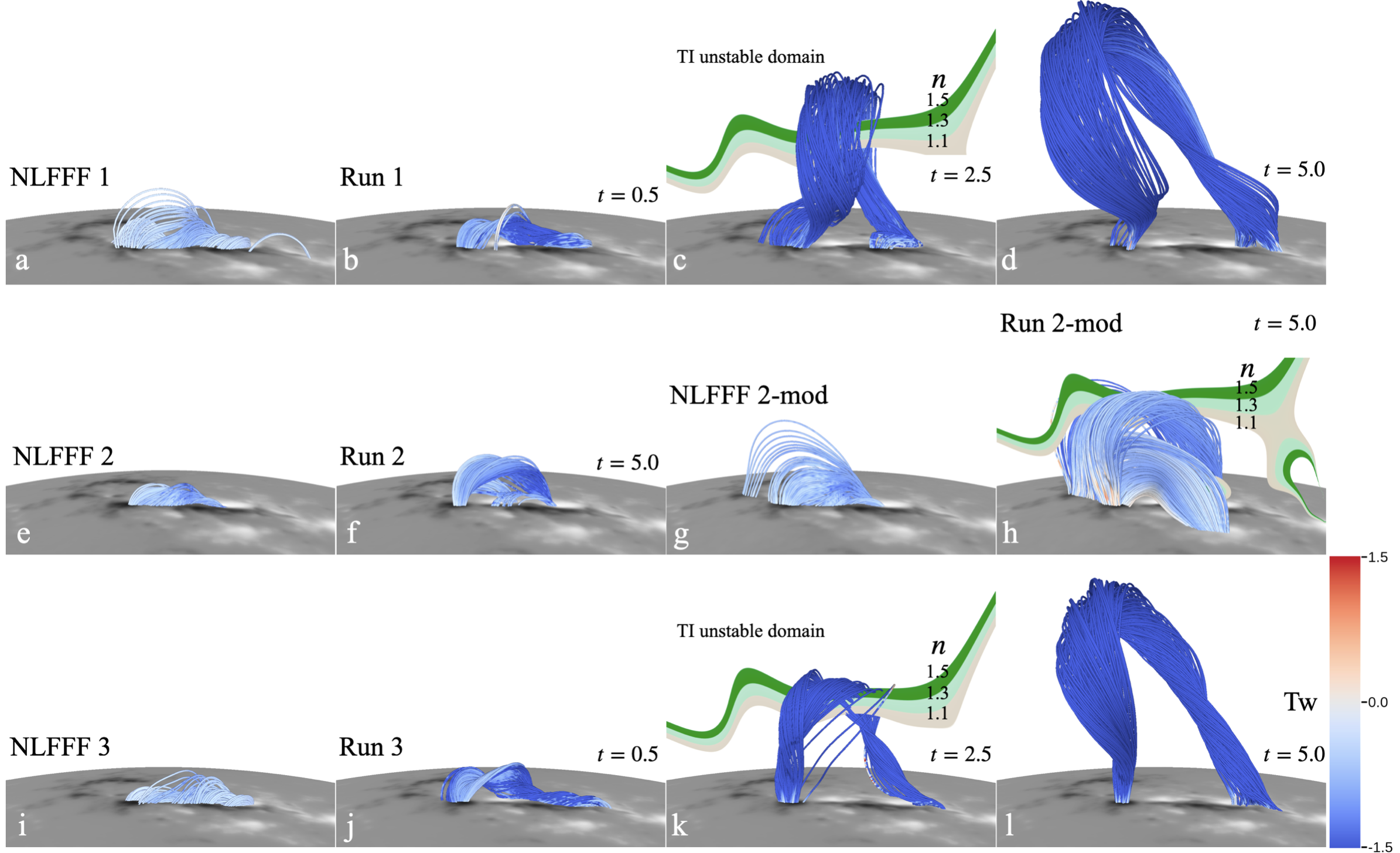}
\caption{
Evolution of the magnetic field configuration in each simulation, with the field lines color-coded by their twist number values.
}
\label{mfr}
\end{figure*}

\begin{figure*}[ht]
\centering
\includegraphics[width=\textwidth]{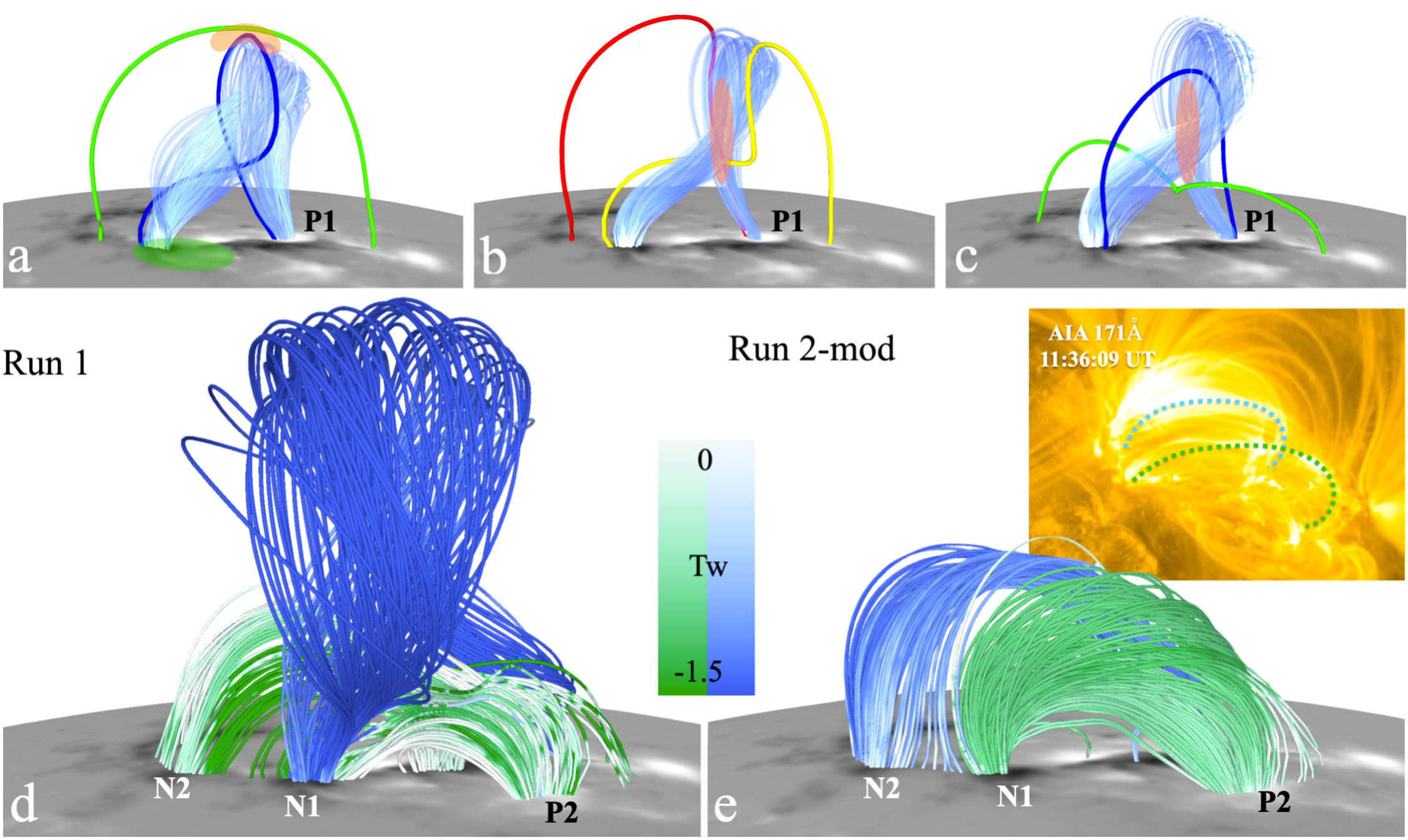}
\caption{
(a–c) Illustration of the two-stage reconnection process using Run 1 as a representative example. The red shaded regions mark the current sheets where magnetic reconnection occurs, while the green shaded region in panel (a) denotes the location where anomalous resistivity is applied in Run 2 and Run 2-mod.
(d) Vertically stacked MFR configuration in the eruptive case, illustrated using Run 1. 
(e) Side-by-side MFR configuration in the confined Run 2-mod case. The upper-right subpanel shows the observed post-flare loops, with the blue and green dashed lines marking the corresponding loop structures associated with the two side-by-side MFRs. 
The field line colors in (d-e) are displayed using two color bars with identical twist number ranges and are used to distinguish different magnetic flux systems.
}
\label{reconnect}
\end{figure*}

Figures~\ref{mfr}(d,l) demonstrate that Runs 1 and 3 successfully reproduce erupting MFRs associated with MFL1 and MFL3. In both cases, the eruption is directed eastward, consistent with the observed propagation directions of CME1 and CME2 and, for MFL3, with the MHD simulation reported by \citet{Liu_2026}. Comparison of the initial reconnection locations shown in Figure~\ref{ribbon}(b) and (h) suggests that successful eruption is expected when reconnection is initiated along the core PIL, where tether-cutting reconnection transforms strongly sheared field lines into a twisted MFR, as illustrated in Figure~\ref{mfr}(b) and (j). At approximately half of the simulation time, for both Run 1 and Run 3, the MFR apex enters the TI-unstable region, where the decay index exceeds 1.5, and a clear separation between the erupting MFR and the underlying magnetic structure appears, as shown in Figure~\ref{reconnect}(d). This suggests that the later stage of the eruption may be driven by TI. 

Different from the erupting MFRs shown in Figure~\ref{mfr} for Runs 1 and 3, corresponding to the two X1.3 flares, Run 2 results in a non-eruptive evolution. An MFR is initially formed through reconnection but does not rise significantly. This result is consistent with the absence of a CME associated with MFL2 in the observations. However, analysis of the MHD outputs in Figure~\ref{rates}(b) shows that the reconnection rate in Run 2 (green curve) is significantly lower than those in Runs 1 and 3 (red and orange curve, respectively), which is inconsistent with the comparable reconnection-rate levels between MFL2 and MFL3 inferred from the observations in Figure~\ref{rates}(a). This indicates that Run 2 does not provide an adequate representation of MFL2, particularly in terms of the magnetic field evolution considered in the following analysis. 

Similar to Run 2, Run 2-mod also reproduces the confined nature of MFL2, as shown in Figure~\ref{mfr}(g–h). Although an MFR forms during the simulation, it remains confined without developing into a successful eruption. The magnitude of its twist number remains below 1.0, and the MFR apex stays within a region where the decay index is below the nominal torus instability (TI) threshold of $n=1.5$. However, despite reproducing the same confined behavior, Run 2-mod provides a more realistic representation of MFL2 because it shows better agreement with the observations in several aspects. 

First, NLFFF 2-mod exhibits a more representative configuration of the overlying magnetic field above the initial sheared field lines along the PIL than NLFFF 2 used in Run 2 shown in Figure~\ref{2mod}(g). A detailed examination of the EUV 171~\AA\ evolution between MFL1 and MFL2 reveals several magnetic arcade structures in the AIA 171$\AA$ observations, indicated by the gray and red contours in Figure~\ref{2mod}(f), that are not reproduced by the NLFFF 2 configuration. Second, the post-reconnection configuration in Run 2-mod consists of two coexisting side-by-side loop structures with comparable twist numbers, in agreement with the post-flare structures observed for MFL2 in Figure~\ref{reconnect}(e). Third, although the reconnection rates derived from the observations and simulations are based on different criteria, Run 2-mod shows a reconnection rate magnitude comparable to those of the two eruptive events, whereas Run 2 produces a substantially smaller value. Finally, the total energy release in Run 2-mod is approximately $1.57\times10^{32}$ erg, comparable to but moderately lower than the values obtained for the two X1.3 flares, $2.08\times10^{32}$ erg for MFL1 and $1.80\times10^{32}$ erg for MFL3. This energy scale is reasonable for the M7.5 flare, whereas Run 2 shows a significantly smaller total energy release of only $0.9\times10^{32}$ erg. 

With Runs 1, 2-mod, and 3 established as appropriate representations of the three flares, the simulated magnetic evolution of the eruptive and confined cases can be analyzed as follows. For the eruptive cases, Runs 1 and 3 show that the initial reconnection occurs in the central region of the PIL and leads to the formation of a twisted MFR. As shown in Figure~\ref{reconnect}(a), as the MFR rises, magnetic field lines near its apex reconnect with the overlying strapping field, producing two newly reconnected field lines. Each resulting field line connects one footpoint of the original MFR to a remote footpoint of the overlying strapping field, as illustrated by the red and yellow field lines in Figure~\ref{reconnect}(b). Subsequently, as part of the inflow toward the reconnection region, a second reconnection occurs at the current sheet, which is commonly formed beneath the erupting MFR in the standard two-ribbon flare scenario. The resulting magnetic connectivity shown in Figure~\ref{reconnect}(c) differs from that expected in the standard CSHKP model. The overlying twisted field line (blue) retains two relatively nearby footpoints, whereas the underlying reconnected field line (green) connects to more distant footpoint locations away from the central region. This evolution of the footpoint locations can also be inferred from Figure~\ref{ribbon}(e, f, i), where the later appearing warm-colored reconnection signatures extend toward the two ends of the reconnection path, in spatial agreement with the AIA 1600~\AA\ observations. Such magnetic connectivity evolution during an eruptive flare is not unique to the present events. A similar configuration of erupting MFRs was reported by \citet{Liu_2025} in MHD simulations of two X-class eruptive flares in AR 11429 and was also identified observationally by \citet{Gou2026} during a failed prominence eruption. This connectivity evolution may facilitate the upward expansion of the MFR more efficiently, as the underlying reconnected field lines progressively extend to larger spatial scales and support the continued rise of the MFR toward the TI-unstable regime, after which torus instability may contribute to driving the subsequent eruption.

For the confined MFL2, Run 2-mod does not develop the vertically stacked MFR configuration seen in Runs 1 and 3. Instead, reconnection produces two adjacent MFRs in a side-by-side configuration, as shown in Figure~\ref{reconnect}(e). This configuration exhibits a much less efficient upward expansion than the vertically stacked configuration of the eruptive cases. The distribution of magnetic twist also differs significantly between the two scenarios. In the vertically stacked configuration, reconnection preferentially transfers twist to the overlying MFR, causing its twist number to increase rapidly and approach 1.5 during the early stage of the eruption, as shown in Figure~\ref{mfr}(b,j). By contrast, in the side-by-side configuration, no single MFR is preferentially enhanced, and the magnetic twist is distributed more evenly between the two structures. The formation of the side-by-side configuration, rather than the eruptive vertically stacked configuration, can be attributed mainly to two factors. First, NLFFF2-mod contains a distinct pre-flare magnetic topology in which the flux system represented by the red field lines in Figure~\ref{2mod}(g) overlies the initially sheared field lines shown in cyan. This overlying structure is likely a consequence of a series of small-scale reconnection events associated with the preceding small flares. Such connectivity cannot be reproduced in NLFFF 2, which is constructed from a potential field, but is obtained in NLFFF 2-mod by using the output of Run 1.5 as the initial condition, thereby preserving the coronal restructuring produced by the earlier reconnection activity. Second, the initial reconnection is relocated from the central portion of the sheared core field and instead occurs near the eastern footpoint of the loop system indicated by green shaded area in Figure~\ref{2mod}(g). Rather than forming a twisted MFR through large-scale tether-cutting reconnection, this localized reconnection alters the connectivity between the core sheared field lines (cyan) and the closely overlying flux system (red), leading to an exchange of their footpoint connections and ultimately producing the side-by-side MFR configuration.

\begin{figure*}[ht]
\centering
\includegraphics[width=\textwidth]{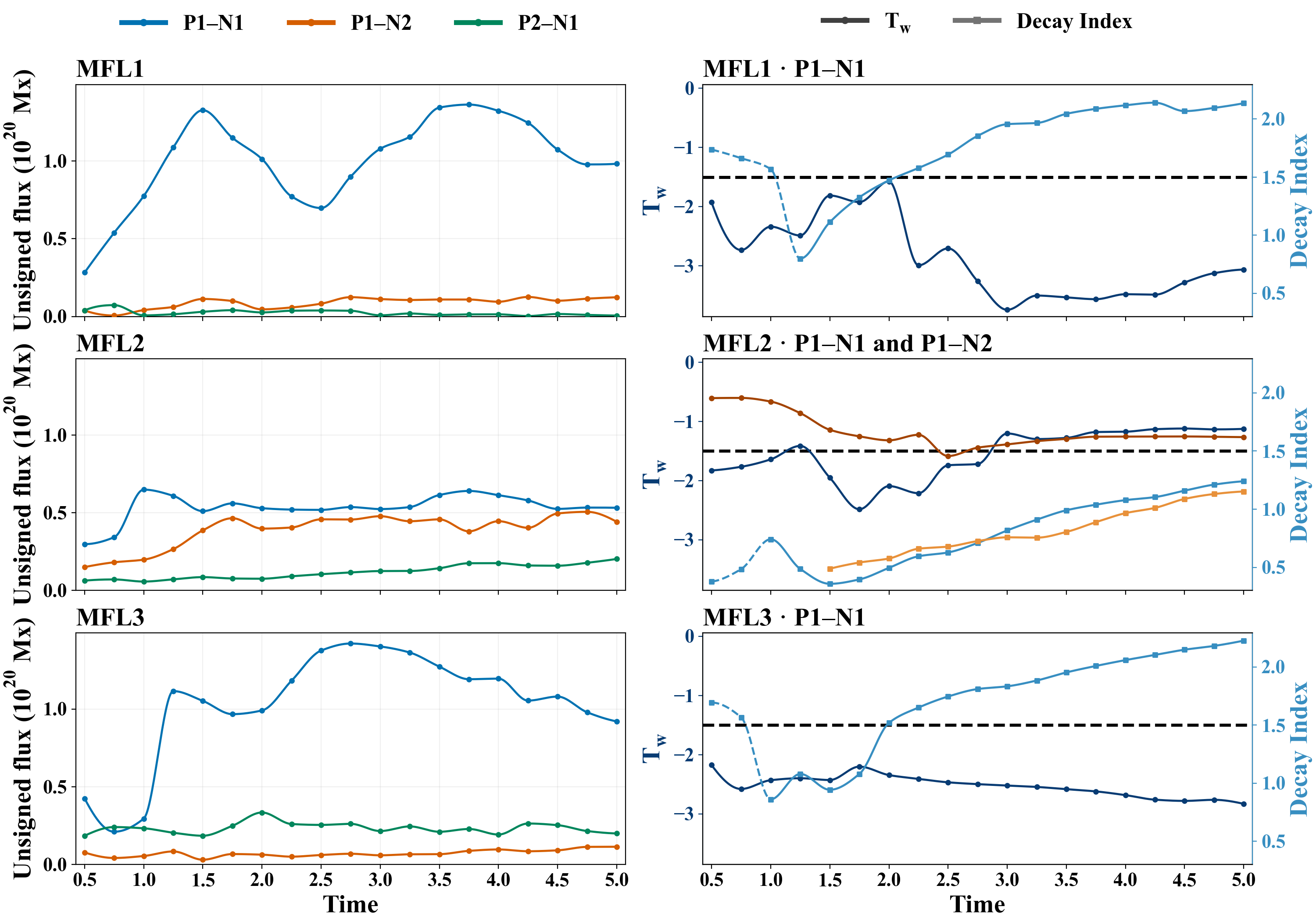}
\caption{Time evolution of magnetic flux, twist, and decay index for MFL1–MFL3 (top to bottom). P1, P2, N1, and N2, marked in Figure~\ref{reconnect}, indicating the four footpoint regions associated with the MFRs. Left panels show the unsigned magnetic flux for the P1–N1, P1–N2, and P2–N1 MFRs. Right panels show the twist number \(T_w\) (darker curves, left axes) and the decay index of the MFR peaks (lighter curves, right axes). Blue denotes P1–N1, and orange denotes P1–N2 in MFL2. The black dashed horizontal line marks both \(T_w=-1.5\) and a decay index of 1.5. Early decay index segments are dashed before t=1.5 for MFL1 and before t=1.0 for MFL2 and MFL3. These early values have limited diagnostic value because they are from localized regions of high decay index close to the initial MFRs.}
\label{MFR_stats}
\end{figure*}

\section{Conclusion and Discussion}

This study presents a series of data-constrained MHD simulations to investigate the initiation mechanisms of two eruptive flares and the confinement mechanism of a flare occurring between them. The use of spherical coordinates allows us to investigate the large-scale evolution of coronal magnetic structures within a more physically realistic geometrical framework, leading to the following main scientific conclusions:

(1) The location of initial magnetic reconnection plays a critical role in determining the subsequent MFR formation and eruption outcome. In the two eruptive flares, tether-cutting reconnection produces vertically stacked MFR configurations that facilitate substantial upward expansion. While the initial reconnection in the confined flare produces a side-by-side MFR configuration with less efficient upward development, preventing a successfully erupting MFR.

(2) Observation-informed modeling is essential for both accurately reconstructing the pre-flare magnetic configuration and reproducing the observed flare evolution. Specifically, AIA UV flare-ribbon evolution is used to identify the preferred reconnection locations for destabilizing the initial magnetic equilibrium and pre-flare AIA observations are used to validate and improve the NLFFF configurations adopted as the initial conditions for the MHD simulations.

(3) High-resolution observations are needed to better constrain the small-scale magnetic evolution associated with flare initiation. Although AIA observations provide valuable constraints on flare-ribbon evolution and coronal magnetic structures, several important questions remain unresolved, including what determines the preferred location of initial reconnection, how small-scale pre-flare activities modify coronal magnetic connectivity, and why flares with similar reconnection locations can exhibit substantially different reconnection rates.

In detail, the results show that the eruptive flares are initiated by tether-cutting reconnection, which forms a twisted MFR and drives its early-stage rise and expansion. As the MFR enters the torus-unstable regime, TI may subsequently contribute to driving the eruption. Simulations performed with the newly developed spherical coordinate code reproduce key features reported in previous studies, including the propagation direction of the erupting MFR \citep{Liu_2026} and the magnetic connectivity that facilitates its efficient upward expansion \citep{Liu_2025}. Meanwhile, the ability of the spherical coordinate simulations to reproduce similar eruptive behavior despite a different numerical treatment suggests an advantage of the spherical geometry for the development and expansion of MFRs. In particular, reconnection enhancement is required only during the initial triggering phase and can cease during the subsequent relaxation, whereas the previous Cartesian implementation required continued reconnection enhancement to sustain the eruptive evolution.

The confinement of MFL2 is attributed to the location of the initial reconnection, which does not lead to the formation of a erupting MFR through tether-cutting reconnection. Instead, the reconnection produces a magnetic configuration with limited upward expansion, preventing the MFR from developing into a successful eruption. The observation-informed simulation of MFL2 indicates that its confinement originates primarily from the initiation phase: the initial reconnection does not produce a magnetic configuration for the formation and upward development of an erupting MFR. This differs from previously reported failed-eruption scenarios, in which an MFR initially rises but is subsequently halted by the overlying strapping field during its expansion \citep{Jiang2023, Liu2021}. 

To quantitatively investigate the eruption mechanisms and their relationship to the vertically stacked and side-by-side MFR configurations, we trace the temporal evolution of the total unsigned magnetic flux, average twist number, and decay index at the MFR apex, as shown in Figure~\ref{MFR_stats}. The four footpoint regions, P1, P2, N1, and N2, marked in Figure~\ref{reconnect}, identify the main magnetic connectivity domains associated with the MFRs in both configurations. The evolution of the unsigned magnetic flux (left panels of Figure~\ref{MFR_stats}) reveals a clear difference between the eruptive and confined cases. For MFL1 and MFL3, the P1–N1 MFR dominates the magnetic flux distribution, consistent with the formation of a vertically stacked configuration in which the overlying MFR undergoes substantial development. In contrast, MFL2 exhibits two MFRs connecting P1–N1 and P1–N2, with comparable magnetic fluxes that are substantially smaller than those of the dominant MFRs in the eruptive cases. Meanwhile, an additional P2–N1 MFR gradually develops. This more distributed magnetic flux configuration is consistent with the side-by-side arrangement identified in Figure~\ref{reconnect}. 

The temporal evolution of the average twist number and decay index further reveals distinct behaviors between the eruptive and confined cases. In all three flares, the average twist number exceeds 2.5 turns, indicating that the MFRs are highly twisted and may be unstable to kink instability (KI). For the eruptive cases, MFL1 and MFL3, the magnitude of the average twist number initially decreases as the MFRs develop upward toward the torus-unstable region. Once the MFR apex reaches the nominal torus instability (TI) threshold of $n=1.5$, both the magnitude of the average twist number and the decay index increase, suggesting that TI may contribute to driving the subsequent eruption. In contrast, despite having similarly large initial twist numbers, the MFRs in MFL2 exhibit a different evolution. The side-by-side configuration produced by reconnection appears less efficiency for upward expansion than the vertically stacked configuration in the eruptive cases. As the average twist number decreases below the adopted KI reference threshold of 1.5, the MFRs remain at heights where the decay index is below 1.5. Consequently, their initial upward development does not transition into a sustained eruption. This behavior is consistent with a possible failed kink driven eruption, in which the initial magnetic configuration does not allow the MFRs to reach the torus instability unstable regime before their twist decreases substantially. Taken together, these results suggest that the initial magnetic twist alone is insufficient to determine whether an MFR will erupt. Instead, the magnetic connectivity established by the initial reconnection plays an important role in controlling the subsequent development of the MFRs. In the eruptive cases, the vertically stacked configuration facilitates upward expansion toward the torus instability unstable region, whereas the side-by-side configuration in MFL2 limits this development despite the presence of substantial initial magnetic twist. Therefore, our results emphasize that the initial reconnection can play a decisive role in determining whether a flare develops into an eruptive or confined event.

Finally, although SDO/HMI and SDO/AIA provide the observations required for the main analyses in this study, a more detailed investigation of the flare initiation process is limited by the lack of complementary observations, particularly from ground-based high-resolution facilities. 
Several questions raised by this study could be further investigated with higher resolution observations. First, the three major flares exhibit different preferred locations of initial magnetic reconnection. Although AIA 1600~\AA\ observations allow us to identify the flare-ribbon evolution, their limited spatial resolution prevents us from fully resolving the fine scale ribbon structures and localized brightenings that may provide important signatures of the reconnection process. Second, the refinement of NLFFF2 remains relatively simplified, as the small scale brightenings and associated coronal loop evolution observed before MFL2 (Figure~\ref{2mod}) are not fully reproduced by the numerical simulation. These small scale activities may play an important role in restructuring the pre-flare coronal magnetic field, highlighting the need for more detailed observational constraints to improve the NLFFF initial conditions. Third, the similar reconnection locations inferred for SFL and MFL3, despite their substantially different reconnection rates, raise the question of which physical conditions govern the magnitude of reconnection activity. Higher-resolution observations may help identify differences in the local magnetic field structure and evolution that are not resolved by the current data. Therefore, future studies combining high resolution magnetic field measurements, multi-wavelength coronal imaging, and observation informed MHD modeling will be valuable for addressing these questions and improving our understanding of flare initiation and eruption mechanisms.

We thank the NASA SDO team for providing the AIA and HMI data. The visualization of magnetic field lines and the presentation of parameters were produced using VAPOR, a product of the National Center for Atmospheric Research (NCAR, \citealt{Li2019}). This study is supported by NSF grants AST-2204384 AGS-2145253 (CAREER), 2309939, 2401229, and 2408174, as well as NASA grants 80NSSC24M0174 (MIRO), 80NSSC23K0406 (HGI),  80NSSC24K1914.

\bibliography{reference.bib}{}
\bibliographystyle{aasjournal.bst}

\end{document}